\documentclass{article}
\usepackage{spconf,amsmath,amssymb,graphicx}
\usepackage{amsthm}
\usepackage{bm}
\usepackage{algorithm}
\usepackage{algpseudocode}

\usepackage{enumitem}
\setlist{nosep, leftmargin=14pt}

\usepackage{mwe} 

\newtheorem{theorem}{Theorem}
\newtheorem{proposition}[theorem]{Proposition}
\newtheorem{corollary}[theorem]{Corollary}
\newtheorem{lemma}[theorem]{Lemma}
\theoremstyle{definition}

\theoremstyle{remark}

\newcommand{\vct}[1]{\bm{#1}}
\newcommand{\mat}[1]{\mathbf{#1}}
\newcommand{\Proj}{\bm{\Pi}} 

\newcommand{\C}{\mathbb{C}}

\newcommand{\im}{\mathrm{i}} 
\newcommand{\range}{\operatorname{range}}
\newcommand{\dist}{\operatorname{dist}}
\newcommand{\norm}[1]{\lVert#1\rVert}
\newcommand{\Ac}{\mat{A}_{c}}
\newcommand{\nc}{n_{c}}
\newcommand{\rc}{r_{c}}

\newcommand{\xcs}{\vct{x}_{c}}
\newcommand{\xpar}{\vct{x}_{\parallel}}
\newcommand{\xperp}{\vct{x}_{\perp}}

\newcommand{\solcs}{\vct{x}_{c}^{\star}}
\newcommand{\solpar}{\vct{x}_{\parallel}^{\star}}
\newcommand{\solperp}{\vct{x}_{\perp}^{\star}}

\newcommand{\erm}{\mathrm{e}}

\title{Multiscale Method for Subsampled Random Phase Retrieval}
\name{Vincent Guillemet, Michael Unser, Jonathan Dong}
\address{Biomedical Imaging Group, \'Ecole polytechnique f\'ed\'erale de Lausanne (EPFL), Lausanne, Switzerland}
\begin{document}
%
    \maketitle
\begin{abstract}
We study phase retrieval from intensity measurements $\vct{y}=|\mat{A}\vct{x}^{\star}|^{2}$ where $\mat{A}$ is a known complex Gaussian matrix, in a multiscale coarse-to-fine setting. 
The coarsening is modeled as a restriction to a known subspace through a prolongation operator.
This turns the coarse problem into a bona fide Gaussian phase-retrieval problem at a more favorable sampling ratio. 
We establish that, if the unknown signal has a high energy concentration in the coarse subspace, then a coarse-to-fine approach reduces the sampling ratio required for recovery.

\end{abstract}
\begin{keywords}
Gaussian measurements, sampling, injectivity, bilinear inverse problem
\end{keywords}

\section{Introduction}
The problem of phase retrieval is to reconstruct a signal $\vct{x}^{\star}\in\C^n$ from the magnitudes of $m$
linear measurements $\vct{y}=|\mat{A}\vct{x}^{\star}|^{2}$ where the phase is lost in the acquisition.
It arises throughout computational imaging, where detectors record
intensities only, in applications such as X-ray crystallography,
ptychography, and optical microscopy~\cite{miao2025computational,dong2023phase}.
There, a central quantity is the \emph{sampling ratio} $r=m/n$, the number of intensity measurements per unknown. 
For generic complex sensing matrices, the intensity map is injective when $m\ge(4n-4)$ \cite{conca2015algebraic}; that is, $r\gtrsim4$. 
Below this threshold, weak recovery holds if the estimator $\hat{\vct{x}}$, in the asymptotic regime, is positively correlated with $\vct{x}^{\star}$ rather than orthogonal to it, as a random guess would be. When the entries of the system matrix $\mat{A}$ are i.i.d. complex Gaussian, \cite{mondelli2018fundamental} locates a
sharp transition at $r_{\mathrm{weak}}=1$. For $r\leq(1-o(1))$ no estimator achieves positive correlation, whereas for $r\geq(1+o(1))$ a spectral estimator with a suitable preprocessing function achieves it. 
As one often wants to recover the solution with as few measurements as possible, exact recovery guarantees are difficult to obtain in such critical scenarios. Although primarily a theoretical issue, the lack of guarantees often translates to more difficult landscapes in which to optimize for signal recovery \cite{sun2018geometric}.

Because the intensity model is nonconvex, recovery algorithms typically fall in two categories: convex lifting
\cite{CandesStrohmerVoroninski} and nonconvex first-order methods.
Within the latter, Wirtinger flow \cite{CandesWF} and its amplitude variants \cite{WangTAF},
minimize a smooth loss by gradient descent from a spectral initialization, and succeed with
high probability once $r$ exceeds a constant. Their success depends on the initialization landing in the basin of attraction of the global
minimizer.
The thresholds above describe what is possible when
$\vct{x}^{\star}$ is an arbitrary vector of $\C^{n}$, with no structure to exploit. In contrast, the
objects encountered in imaging are not arbitrary and their energy is typically well concentrated in coarse scales. 

Our starting point is the observation that this
prior information can be converted directly into a more favorable sampling ratio. Restricting the
unknown to a coarse domain of dimension $n_{c} < n$ leaves the number of measurements
unchanged while it reduces the number of unknowns, so that the coarse problem is solved at an
effective ratio $r_{c}=m/n_{c} > r.$ This allows us to devise a coarse-to-fine algorithm for phase
retrieval. We consider the case where the entries of the system matrix $\mat{A}$ are i.i.d. standard complex Gaussians random variables.
We then show that the multiscale Algorithm \ref{alg:twoscale}, in a subsampling regime, 
\begin{itemize}
  \item[i.] provides a coarse scale estimate that has a higher correlation with the ground truth than standard spectral initializations, and
  \item[ii.] improves the final reconstruction by using this coarse-scale estimate to warm-start the fine-scale optimization.
\end{itemize}
\textbf{Relation to prior work.}
Sparsity and structured sparsity~\cite{cai2016optimal, jagatap2017fast}, learned-dictionary priors~\cite{tillmann2016}, and learned image
priors~\cite{ducotterd2026breakingweakrecoverylimit} exploit low-dimensional signal structure to facilitate phase retrieval. 
Multilevel methods have also been developed for Fourier phase
retrieval~\cite{seifert2006,fung2020} to accelerate optimization.
Here, we study how coarsening improves the sampling regime for
Gaussian measurements by reducing the number of unknowns while
retaining all measurements.

\section{Definitions}

\subsection{Coarse domain and coarse forward model}
The coarse domain is $\C^{\nc}$ with $1\le\nc\le n$. 
It is tied to the fine domain by a \emph{prolongation} operator $\mat{P}\in\C^{n\times\nc}$ with $\mat{P}^{*}\mat{P}=\mat{I}_{\nc}$. The $^{\ast}$ denotes the Hermitian conjugation.
The columns of $\mat{P}$ span the \emph{coarse subspace} $V_c:=\range(\mat{P})$ of dimension $\nc$, with orthogonal projector $\mat{P}\mat{P}^{*}$. 
The map $\mat{P}$ prolongs a coarse vector to the fine grid, and $\mat{P}^{*}$ restricts a fine vector to the coarse grid.
Any fine signal $\bm{x}$ then splits orthogonally as $\bm{x}=\xpar+\xperp$ with $\xpar=\Proj\bm{x}$ and $\xperp=(\mat{I}-\Proj)\bm{x}$.
The \emph{coarse representative} is $\xcs:=\mat{P}^{*}\bm{x}\in\C^{\nc}$ and the relative off-subspace energy is $\rho:=\norm{\xperp}/\norm{\bm{x}}$.

Restricting the fine sensing matrix to the coarse subspace yields the coarse
sensing matrix and the \emph{coarse sampling ratio}
\begin{equation}
  \Ac:=\mat{A}\mat{P}\in\C^{m\times\nc},
  \qquad
  \rc:=\frac{m}{\nc}=\frac{n}{\nc}\,r .
  \label{eq:Ac}
\end{equation}

\begin{algorithm}[t]
\caption{Two-scale Resolution of Phase Retrieval}
\label{alg:twoscale}
\begin{algorithmic}[1]
\Require $\vct{y}=|\mat{A}\vct{x}^{\star}|^{2}$, sensing matrix $\mat{A}$, prolongation $\mat{P}$, loss $\ell$, preprocessing function $\mathcal{T}$
\State $\Ac\gets\mat{A}\mat{P}$ \Comment{coarse operator, \eqref{eq:Ac}}
\State $\vct{x}_{0}\gets\textsc{SpectralInit}(\Ac,\vct{y};\mathcal{T})$ \Comment{spectral init in $\C^{\nc}$}
\State $\hat{\vct{x}}_{c}\gets\textsc{Solve}(\Ac,\vct{y},\vct{x}_{0};\ell)$ \Comment{solve coarse problem}
\State $\hat{\vct{x}}\gets\textsc{Solve}(\mat{A},\vct{y},\mat{P}\hat{\vct{x}}_{c};\ell)$ \Comment{warm-start at $\mat{P}\hat{\vct{x}}_{c}$}
\State \Return $\hat{\vct{x}}$
\end{algorithmic}
\end{algorithm}

\noindent Because $\mat{P}^{*}\mat{P}=\mat{I}_{\nc}$, the matrix $\Ac$ is again a \emph{standard} complex Gaussian sensing matrix, now at sampling $\rc$. Coarsening thus trades dimension for sampling as $\nc<n$ implies $\rc>r$, which is the structural gain the multiscale scheme exploits. 
For example, in the isotropic two-dimensional downsampling with $\nc=n/4$ and $\rc=4r$, each level quadruples the sampling ratio.
In this work, we choose $\mat{P}^{\ast}$ as the \texttt{sym4} wavelet transform, which has a natural multiscale structure.\footnote{Any subspace restriction is possible, e.g., a low-pass filter or a learned dictionary, the only requirement being that it concentrates most of the signal energy. We found that all standard wavelet transforms yield similar results.}

\subsection{Two-scale phase retrieval}
\label{ssec:algo}

Our proposed Algorithm~\ref{alg:twoscale} solves the coarse problem and prolongs its solution to
warm-start the fine problem.
Each stage returns a minimizer of $\vct{x}\mapsto\ell(\vct{y},|\mat{B}\vct{x}|^{2})$, where
$\ell(\vct{y},\cdot)$ measures the discrepancy between the measurements $\vct{y}$ and the
predicted intensities $|\mat{B}\vct{x}|^{2}$.
The matrix $\mat{B}$ is the sensing matrix of that stage: $\Ac$ for the coarse stage, then
$\mat{A}$ for the fine stage.
The solver $\textsc{Solve}(\mat{B},\vct{y},\vct{x}_{0};\ell)$ is left unspecified. Any iterative phase retrieval method may be used, initialized from the current estimate $\vct{x}_{0}$.
The coarse stage is initialized by the spectral estimate
$\textsc{SpectralInit}(\Ac,\vct{y};\mathcal{T})=\lambda\,\vct{v}$, where $\vct{v}$ is the leading
eigenvector of $\tfrac1m\sum_{i}\mathcal{T}(y_{i}/\bar{y})\,\vct{b}_{i}\vct{b}_{i}^{*}$
($\vct{b}_{i}^{*}$ the $i$th row of $\Ac$), $\bar{y}=\tfrac1m\sum_{i}y_{i}$,
$\lambda=\bar{y}^{1/2}$ estimates the signal norm, and $\mathcal{T}$ is a preprocessing function
applied to the normalized intensities. As alternative to the plain choice $\mathcal{T}(y)=y$, which recovers the standard spectral initialization \cite{CandesWF}, we use the ratio-dependent optimal design
$\mathcal{T}_{r_c}(y)\;=\;\frac{y-1}{y+\sqrt{r_c}-1}$ of~\cite{mondelli2018fundamental}, which attains the optimal weak-recovery threshold for noiseless complex Gaussian phase retrieval. 
It is referred to as the ``MM init". As we refine the scale, we update the solution to $\mat{P}\hat{\vct{x}}_{c}$ (prolongation).
In our experiments, we use an iterative gradient descent solver, based on the Wirtinger flow, with
a backtracking line search and the amplitude loss
$\ell(\vct{y},\vct{z})=\tfrac1{2m}\norm{\sqrt{\vct{y}}-\sqrt{\vct{z}}}_{2}^{2}$.
We refer to it as the multiscale Wirtinger flow (MWF).
Phase retrieval determines $\vct{x}^{\star}$ only up to a global phase, so errors are measured
by the distance
$\dist(\vct{u},\vct{v})\;:=\;\min_{\phi\in[0,2\pi)}\,\norm{\vct{u}-\erm^{\im\phi}\vct{v}}.$

\section{Phase retrieval with Perfectly Concentrated Signals}
\label{sec:fine}

A signal $\bm{x}^{\star}$ is \emph{perfectly concentrated} on the coarse scale when $\solperp=0$, i.e.\ $\vct{x}^{\star}=\mat{P}\xcs^{\star}\in V_{c}$.
This section determines the sampling that recovers such a signal.

\begin{proposition}
\label{prop:concentrated}
Suppose that $\solperp=0$. If $m\ge(4\nc-4)$, equivalently, $r\ge(4\frac{\nc}{n}-\frac{4}{n})$, then with probability one the map $|\mat{A}\cdot|^{2}$ is injective on $V_c$ up to a global phase.
\end{proposition}

The proof follows from Theorem~1.1 of~\cite{conca2015algebraic} applied in dimension $\nc$.
The restriction of $\vct{x}^{\star}$ to a known $\nc$-dimensional subspace lowers the required fine ratio by the factor $\nc/n$.
For example, when $\mat{P}$ is the isotropic two-dimensional downsampling operator, the bound becomes $r\ge (1-4/n)$.

\begin{figure}
\centering 
\includegraphics[width=0.49\textwidth]{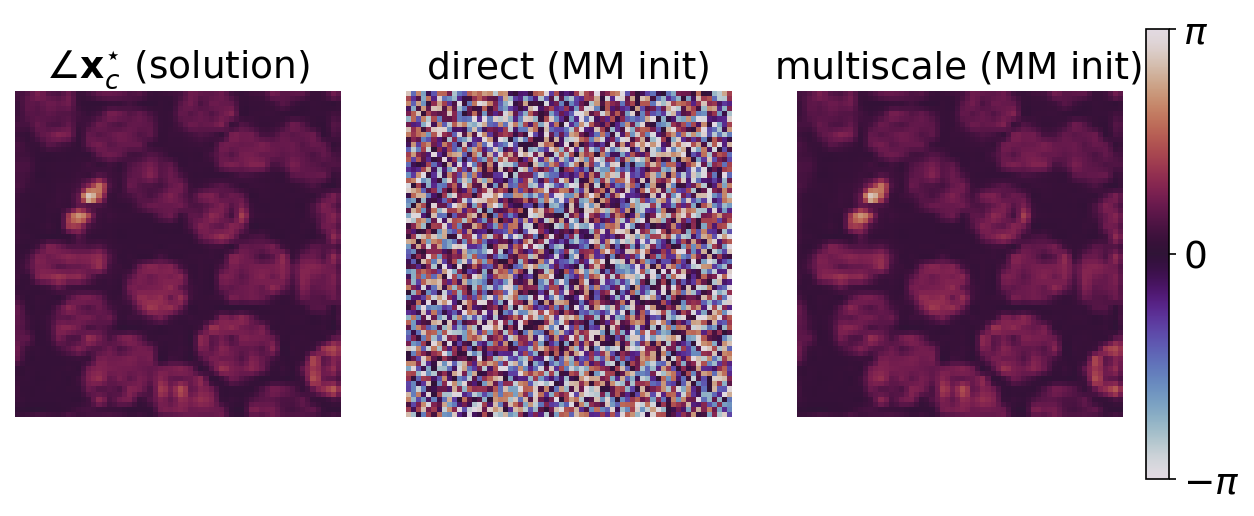}
\caption{Recovery at $r=1$ of a signal living on the coarse grid.}
\label{fig:coarse_signal_r1_recon}
\end{figure}

We illustrate Proposition~\ref{prop:concentrated} with a numerical experiment.
The coarse signal is $\solcs=\mat{P}^{\ast}\erm^{\im\pi\vct{c}}$, where $\erm^{\im\pi\vct{c}}$ (Figure~\ref{fig:coarse_signal_r1_recon}, top left) is the complex exponential of a $64\times64$ cell image\footnote{It is derived from the nuclei channel ($z=30$) of the
\texttt{cells3d} confocal fluorescence stack, data provided by the Allen
Institute for Cell Science and distributed with \texttt{scikit-image}.}.
We recover the fine signal $\solpar=\mat{P}\solcs$ from the measurement $\bm{y}=\vert\mat{A}\solpar\vert^2$ and sampling ratio $r=1$ with two algorithms.
First, by a direct Wirtinger flow on the fine scale~\cite{CandesWF}, and second, by the MWF.
We report the relative error $\dist(\hat{\vct{x}},\solpar)/\norm{\solpar}$ averaged over $10$ realizations.
The direct method fails, with error $1.214 \pm 0.016$, whereas the two-scale method leverages the coarse ratio $\rc=4$ and recovers the ground truth to machine precision, with error $(8.7\pm0.9)\times10^{-16}$. 
We next examine how energy outside the coarse subspace affects the accuracy of the coarse reconstruction.

\section{Per-scale recovery under misspecification}
\label{sec:coarse}
This section investigates the scenario $\solperp\neq0$, where the coarse problem is misspecified: in general no $\bm{x}_c\in\C^{\nc}$ satisfies $\vct{y}=|\mat{A}\bm{x}^{\star}|^{2}=|\Ac\bm{x}_c|^{2}$.
We fit the data in the \emph{amplitude} metric and let $\hat{\vct{x}}_c$ minimize
\begin{equation}
\hat{\vct{x}}_c\in\underset{\bm{x}\in\C^{\nc}}{\text{argmin}}\ \tfrac{1}{2m}\big\|\sqrt{\vct{y}}-|\Ac\bm{x}|\big\|_2^2.
\label{eq:fit2}
\end{equation}
We control $\dist(\hat{\vct{x}}_{c},\xcs^{\star})$ by the off-subspace energy $\rho=\norm{\xperp^{\star}}/\norm{\vct{x}^{\star}}$.
The proof of Theorem \ref{thm:perscale} is in Section \ref{sec:proofs}.

\begin{theorem}
\label{thm:perscale}
There exist constants $c,c_{0},C_0>0$ such that, if $\rc=\tfrac{n}{\nc}\,r\ge C_{0}$, then with probability at least $1-6\erm^{-cm}$
\begin{equation}
  \frac{\dist(\hat{\vct{x}}_{c},\,\xcs^{\star})}{\norm{\vct{x}^{\star}}}
  \ \le\ \frac{2\sqrt{2}}{c_{0}}\,\rho.
  \label{eq:perscale}
\end{equation}
\end{theorem}

\noindent The distance bound translates into a correlation guarantee, which quantifies the quality of the warm start passed to the fine scale.
Let $\cos\theta:=|\langle\hat{\vct{x}}_{c},\xcs^{\star}\rangle|/\norm{\hat{\vct{x}}_{c}}\,\norm{\xcs^{\star}}$ be the correlation between the coarse estimate and the coarse target.

\begin{figure}
\centering 
\includegraphics[width=0.45\textwidth]{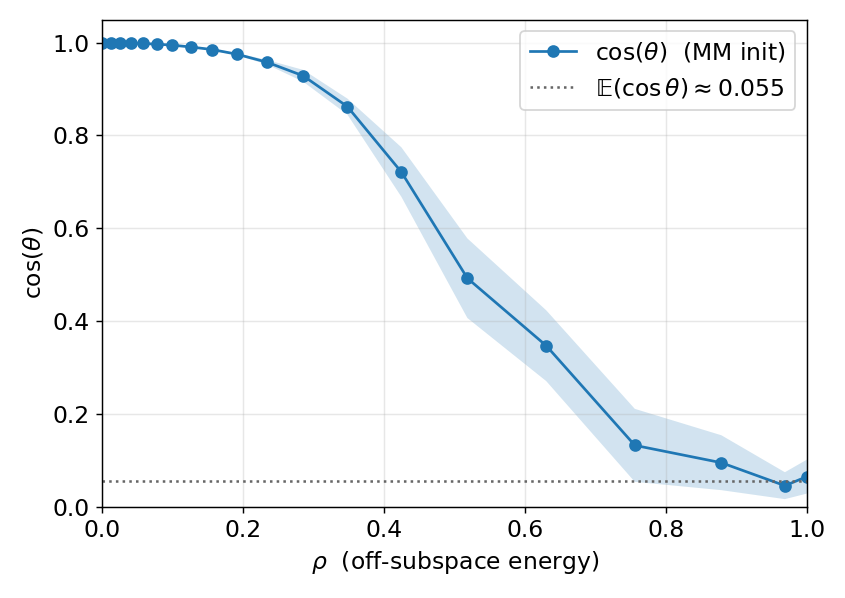}
\caption{MWF recovery of the coarse information of the cell image, measured by the correlation $\cos\theta_{\omega}$ as a function of the off-subspace energy $\rho_{\omega}$. The shaded region shows $\pm$ one standard deviation over $10$ realizations of $\mat{A}$.}
\label{fig:omega}
\end{figure}

\begin{corollary}
\label{cor:corr}
Under the conditions of Theorem~\ref{thm:perscale},
\begin{equation}
  \cos\theta\ \ge\ 1-\frac{\dist(\hat{\vct{x}}_{c},\xcs^{\star})^{2}}{2\,\norm{\hat{\vct{x}}_{c}}\,\norm{\xcs^{\star}}}.
  \label{eq:corr}
\end{equation}
\end{corollary}

\begin{proof}
Write $a=\norm{\hat{\vct{x}}_{c}}^{2}$, $b=\norm{\xcs^{\star}}^{2}$, $t=|\langle\hat{\vct{x}}_{c},\xcs^{\star}\rangle|$, so $\cos\theta=t/\sqrt{ab}$.
Subtracting $(\sqrt a-\sqrt b)^{2}=a+b-2\sqrt{ab}$ from the identity $\dist(\hat{\vct{x}}_{c},\xcs^{\star})^{2}=a+b-2t$ gives $2\sqrt{ab}\,(1-\cos\theta)=\dist(\hat{\vct{x}}_{c},\xcs^{\star})^{2}-(\sqrt a-\sqrt b)^{2}\le\dist(\hat{\vct{x}}_{c},\xcs^{\star})^{2}.$
\end{proof}

The coarse estimate thus aligns with the coarse target as the signal concentrates on the coarse subspace. In other words $\cos\theta\to1$ as $\rho\to0$.
Equation~\eqref{eq:corr} is best read against a random baseline.
If $\hat{\vct{x}}_{c}\sim\mathcal{CN}(0,\mat{I}_{\nc})$, then $\cos^{2}\theta\sim\mathrm{Beta}(1,\nc-1)$. Indeed, by unitary invariance $\cos^{2}\theta=|g_{1}|^{2}/\sum_{i=1}^{\nc}|g_{i}|^{2}$ with $\vct g\sim\mathcal{CN}(0,\mat{I}_{\nc})$, a ratio $X/(X+Y)$ of independent $X\sim\mathrm{Gamma}(1)$ and $Y\sim\mathrm{Gamma}(\nc-1)$ \cite{leemis2008univariate}. Hence $  \mathbb{E}[\cos\theta]=\frac{\sqrt\pi}{2}\,\frac{\Gamma(\nc)}{\Gamma(\nc+\tfrac12)}\ \sim\ \frac{\sqrt\pi}{2\sqrt{\nc}}.
$

A random coarse vector therefore correlates only at level $\Theta(\nc^{-1/2})$.
We illustrate our theoretical results with a numerical experiment in Figure~\ref{fig:omega}.
Let $\bm{x}^{\star}=\erm^{\im\pi\bm{c}}$, with $\bm{c}$ the $32\times32$ cell image, and split it as $\bm{x}_{\omega}^{\star}=(1-\omega)\solpar+\omega\solperp$, $\omega\in[0,1]$.
At sampling ratio $r=1$, we recover the coarse target $\solcs=\mat{P}^{*}\solpar$ from $\bm{y}_{\omega}=\vert\mat{A}\bm{x}_{\omega}^{\star}\vert^2$.
For $\omega=0$ the signal is perfectly concentrated and recovery is exact (Section~\ref{sec:fine}); for $\omega=1$ the measurement carries no coarse information and recovery is impossible.
Let $\hat{\bm{x}}_{\omega,c}\in\C^{\nc}$ be the coarse estimate. 
We report the correlation $\cos\theta_{\omega}=\frac{|\langle\hat{\vct{x}}_{\omega,c},\xcs^{\star}\rangle|}{\norm{\hat{\vct{x}}_{\omega,c}}\,\norm{\xcs^{\star}}}$ against the off-subspace energy $\rho_{\omega}=\frac{\omega\norm{\xperp^{\star}}}{\norm{\vct{x}^{\star}_{\omega}}}.$
It reveals three regimes, perfect reconstruction, weak (inexact) reconstruction, and no reconstruction where $\hat{\bm{x}}_{\omega,c}$ correlates with $\solcs$ like a random vector. 
This confirms, alongside Theorem~\ref{thm:perscale}, that the coarse information is well recovered at $r=1$ when the signal concentrates on the coarse subspace.
The resulting estimate can warm-start the fine-scale optimization.

\section{Multiscale Sampling Gains}

\begin{figure}
  \includegraphics[width=0.48\textwidth]{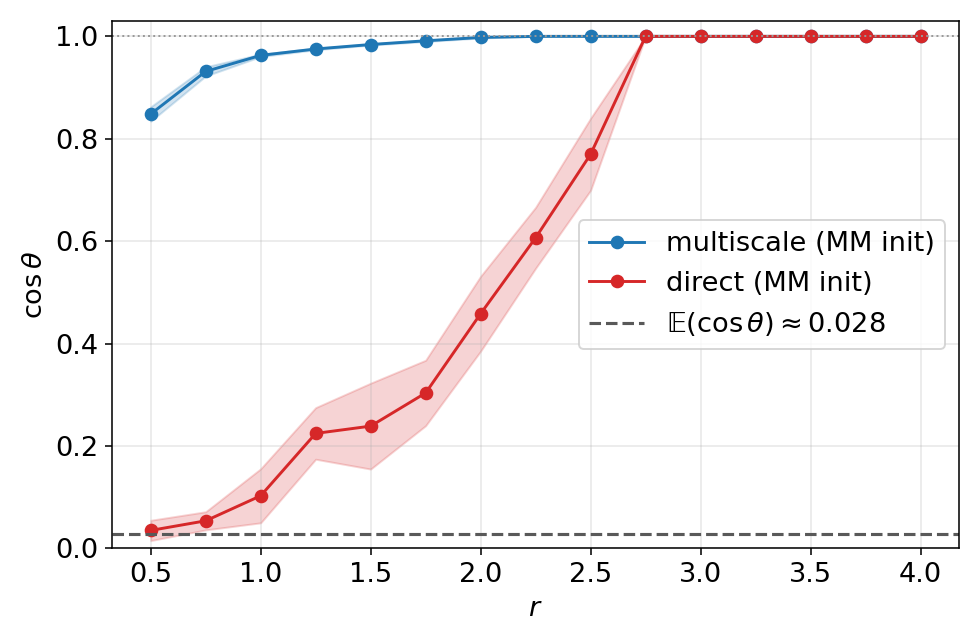}
  \caption{Correlation with the ground truth versus sampling ratio $r$, for standard and MWF ($10$ realizations of $\mat{A}$).}
  \label{fig:sampling_curve}
\end{figure}
\begin{figure}
  \center
  \includegraphics[width=0.49\textwidth]{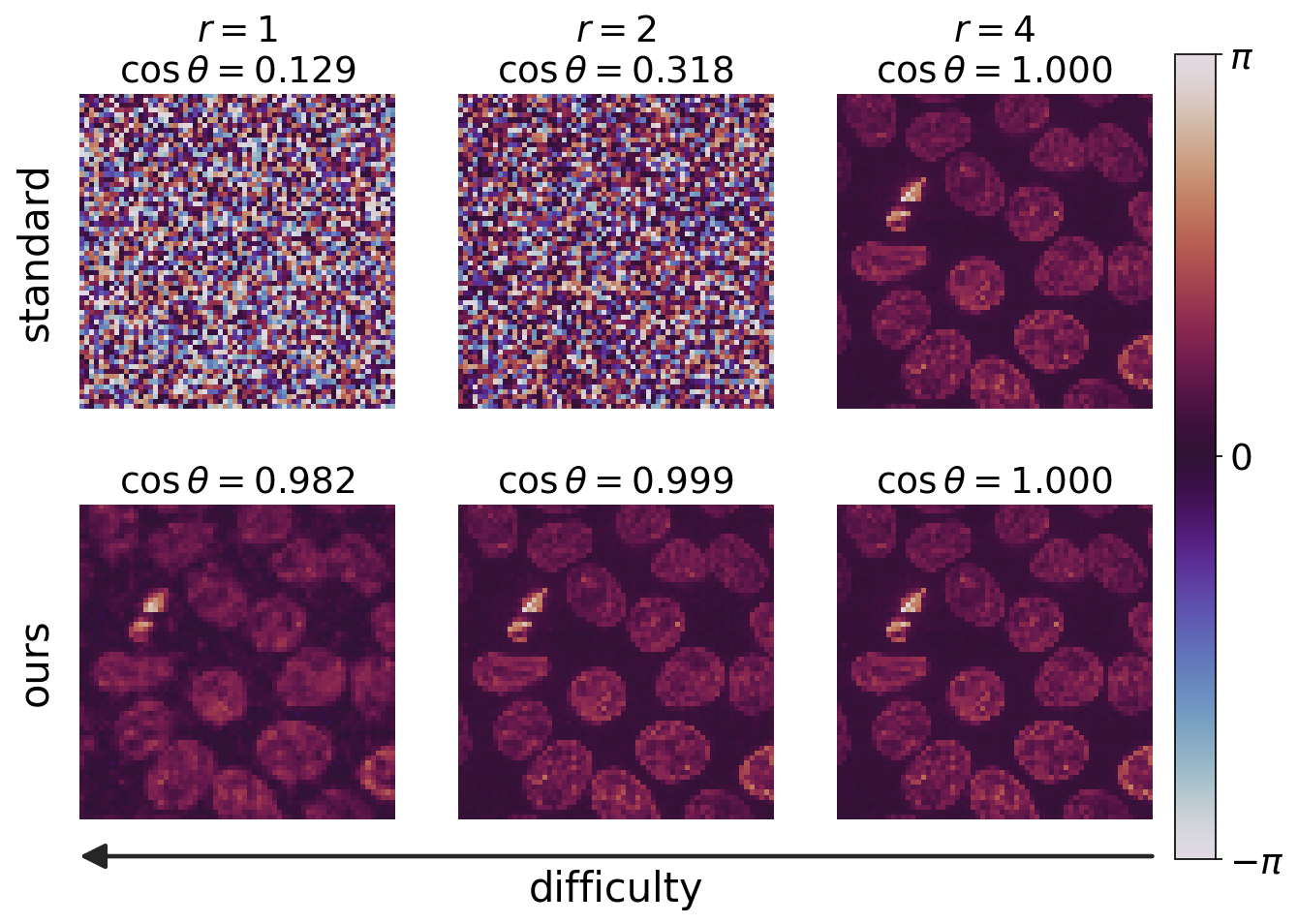}
  \caption{Recovered phase maps for $n=64$ at several sampling ratios $r$, for MWF.}
  \label{fig:phases_64}
\end{figure}

We reconstruct $\bm{x}^{\star}=\erm^{\im\pi\bm{c}}\in\C^{n\times n}$ from the measurement
$\bm{y}=\vert\mat{A}\bm{x}^{\star}\vert^{2}$ for several sampling ratios $r\in[0.5,\,4]$.
We use the standard Wirtinger flow (WF) and its multiscale counterpart (MWF), which starts at
the coarse scale $8\times 8$. The number of iterations is the same in both instances.
For $n=32$, the correlations are displayed in Figure~\ref{fig:sampling_curve}.
MWF generally outperforms WF. The latter is exact
for $r\geq 2.75$, and the former for $r\geq 2.25$. As expected WF performs well
below the threshold $r=4-\frac{4}{n^{2}}$ because of the preprocessing function $\mathcal{T}$. 
Thus, MWF
gains a band of width $0.5$ over which it reconstructs exactly. It also reduces the
variance for all values of $r$, and produces inexact but visually satisfactory reconstructions
at $r=1$, below the weak recovery limit of~\cite{mondelli2018fundamental}.
We perform the same experiment for $n=64$; the phases are displayed in
Figure~\ref{fig:phases_64}.
The multiscale approach recovers the signal well for $r=2$ and provides a rough estimate for
$r=1$.

\section{Discussion}
The gain rests on the property of the Gaussian ensemble that any restriction
$\mathbf{A}\mathbf{P}$ is a sensing matrix of the same type with the same
number of rows. Thus, each measurement in the coarse domain stays informative while the number of unknowns drops and the ratio rises. Real-world structured modalities lack this property. For Fourier measurements, coarsening the unknown also coarsens the informative measurements, and the ratio does not improve. Extending the method to such modalities requires a prolongation adapted to the measurement operator. 
Structured random sensing models~\cite{hu2025structured,hu2026structured} offer a promising setting for extending this approach beyond Gaussian measurements.

\section{Proofs}
\label{sec:proofs}

Lemmas~\ref{lem:noise} and~\ref{lem:rip} prepare the proof of Theorem \ref{thm:perscale}. The first step bounds the amplitude residual of the coarse target,
\begin{equation}
  \xi\;:=\;\sqrt{\vct{y}}-|\Ac\xcs^{\star}|\;=\;|\mat{A}\vct{x}^{\star}|-|\mat{A}\xpar^{\star}|,
  \label{eq:eta}
\end{equation}
which also bounds the error since $\hat{\vct{x}}_c$ minimizes \eqref{eq:fit2}:
\begin{equation}
  \tfrac1{\sqrt m}\big\||\Ac\hat{\vct{x}}_{c}|-\sqrt{\vct{y}}\big\|_{2}
  \ \le\ \tfrac1{\sqrt m}\|\xi\|_{2}.
  \label{eq:fit}
\end{equation} 

\begin{lemma}
\label{lem:noise}
The inequality $\tfrac1{\sqrt m}\|\xi\|_{2}\ \leq\ \sqrt{2}\rho\,\norm{\vct{x}^{\star}}
$ holds with probability at least $1-\erm^{-cm}$.
\end{lemma}

\begin{proof}[Proof of Lemma \ref{lem:noise}]
For each $i$, with $\vct{a}_{i}^{*}$ the $i$th row of $\mat{A}$ and $\vct{x}^{\star}=\xpar^{\star}+\xperp^{\star}$, the reverse triangle inequality gives $  |\xi_{i}|=\big||\vct{a}_{i}^{*}\vct{x}^{\star}|-|\vct{a}_{i}^{*}\xpar^{\star}|\big|\le|\vct{a}_{i}^{*}(\vct{x}^{\star}-\xpar^{\star})|=|\vct{a}_{i}^{*}\xperp^{\star}|:=|z_{i}|.$
Squaring and summing, $\|\xi\|_{2}\le\|z\|_{2}$ deterministically.
The rows $\vct{a}_{i}^{*}$ are i.i.d.\ $\mathcal{CN}(0,\mat{I}_{n})$, so the entries $z_{i}=\vct{a}_{i}^{*}\xperp$ are independent.
Each is a linear functional of a complex Gaussian vector with
$\mathbb{E}|z_{i}|^{2}=(\xperp^{\star})^{*}\,\mathbb{E}[\vct{a}_{i}\vct{a}_{i}^{*}]\,\xperp^{\star}=\norm{\xperp^{\star}}^{2}$ and $\mathbb{E}z_{i}=0$, hence $z_{i}\sim\mathcal{CN}(0,\norm{\xperp^{\star}}^{2})$.
Writing $z_{i}=\norm{\xperp^{\star}}\,\zeta_{i}$ with $\zeta_{i}\sim\mathcal{CN}(0,1)$ i.i.d., the variables $|\zeta_{i}|^{2}$ are i.i.d., have mean $1$, and are sub-exponential.
By Bernstein's inequality \cite[Proposition 5.16]{Vershynin2012}, there is an absolute $c>0$ with $\Pr\!\Big(\tfrac1m\textstyle\sum_{i=1}^{m}|\zeta_{i}|^{2}>2\Big)\le\erm^{-cm}.$
On the complementary event $\tfrac1m\|z\|_{2}^{2}=\norm{\xperp^{\star}}^{2}\,\tfrac1m\sum_{i}|\zeta_{i}|^{2}\le2\norm{\xperp^{\star}}^{2}$, so with the pointwise bound and $\norm{\xperp^{\star}}=\rho\norm{\vct{x}^{\star}}$, one gets $  \tfrac1{\sqrt m}\|\xi\|_{2}\le\tfrac1{\sqrt m}\|z\|_{2}\le\sqrt2\,\rho\,\norm{\vct{x}^{\star}}$.
\end{proof}

 Then, the distance is controlled by $\big\||\Ac\vct{u}|-|\Ac\vct{v}|\big\|_{2}$.

\begin{lemma}
\label{lem:rip}
There exist constants $c,c_{0},C_0>0$ such that, if $m\geq C_0n_c$, then with probability at least $1-5\erm^{-cm}$, $\tfrac1{\sqrt m}\big\||\Ac\vct{u}|-|\Ac\vct{v}|\big\|_{2}
  \ \ge\ c_{0}\,\dist(\vct{u},\vct{v})$
for all $\vct{u},\vct{v}\in\C^{\nc}$.
\end{lemma}

\begin{proof}[Proof of Lemma \ref{lem:rip}]
Set $S:=\tfrac1{\sqrt m}\||\Ac\vct{u}|-|\Ac\vct{v}|\|_{2}$, $p_{i}:=|(\Ac\vct{u})_{i}|$, $q_{i}:=|(\Ac\vct{v})_{i}|\ge0$. We establish the inequalities
\begin{align}
  &\tfrac1m\big\||\Ac\vct{u}|^{2}-|\Ac\vct{v}|^{2}\big\|_{1}=\tfrac1m\sum_{i}|p_{i}-q_{i}|\,(p_{i}+q_{i})\notag\\
  \leq&S\,\Big(\tfrac1m\textstyle\sum_{i}(p_{i}+q_{i})^{2}\Big)^{1/2}\le S\Big(\tfrac2m\big(\|\Ac\vct{u}\|_{2}^{2}+\|\Ac\vct{v}\|_{2}^{2}\big)\Big)^{1/2}\nonumber\\
  \le&S\sqrt2\,K\,\big(\norm{\vct{u}}^{2}+\norm{\vct{v}}^{2}\big)^{1/2},\label{eq:normK}
\end{align}  
where we used in \eqref{eq:normK} the fact that, because $\Ac=\mat{A}\mat{P}$ is an $m\times\nc$ standard complex Gaussian matrix, its largest singular value satisfies, with $K:=2+\rc^{-1/2}$, $\sigma_{\max}(\Ac)\ \le\ 2\sqrt m+\sqrt{\nc}\le\ K\sqrt{m},$
with probability at least $1-2\erm^{-\frac{m}{2}}$ \cite[Corollary 5.35]{Vershynin2012}. For $\kappa:=0.47$ and constants $c_1,C_0>0$, if $m\geq C_0\nc$ then, with probability at least $1-3\erm^{-c_{1}m}$~\cite[Lemma 5.1 with $\delta=\frac{1}{6}$]{CandesStrohmerVoroninski}, for $\mat{Z}=\vct{u}\vct{u}^{*}-\vct{v}\vct{v}^{*},$
\begin{equation}
  \label{eq:Flemma3}
\kappa\,\|\mat{Z}\|_{F}\leq\sqrt{2}\kappa\,\|\mat{Z}\|_{op}\leq\tfrac1m\||\Ac\vct{u}|^{2}-|\Ac\vct{v}|^{2}\|_{1}.
\end{equation}
The probability that both events hold simultaneously is at least $1-5\erm^{-\min(0.5,c_1)m}$.
Finally, we argue that \eqref{eq:Flemma3} is lower bounded as 
\begin{equation}
  \tfrac\kappa{\sqrt2}\,\dist(\vct{u},\vct{v})\,\big(\norm{\vct{u}}^{2}+\norm{\vct{v}}^{2}\big)^{1/2}\leq\kappa\big\|\vct{u}\vct{u}^{*}-\vct{v}\vct{v}^{*}\big\|_{F}
  \label{eq:lift}
\end{equation}
and combining \eqref{eq:normK}, \eqref{eq:Flemma3}, and \eqref{eq:lift} yields the desired inequality with $c_{0}=\kappa/(2K)$. 
It remains to prove \eqref{eq:lift}. 
Let $a=\norm{\vct{u}}^{2}$, $b=\norm{\vct{v}}^{2}$ and $t=|\langle\vct{u},\vct{v}\rangle|\in[0,\sqrt{ab}]$; the identities $\|\vct{u}\vct{u}^{*}-\vct{v}\vct{v}^{*}\|_{F}^{2}=a^{2}+b^{2}-2t^{2}$ and $\dist(\vct{u},\vct{v})^{2}=a+b-2t$ give $  \|\vct{u}\vct{u}^{*}-\vct{v}\vct{v}^{*}\|_{F}^{2}-\tfrac12(a+b)\,\dist(\vct{u},\vct{v})^{2}=\tfrac12(a-b)^{2}+t(a+b)-2t^{2},$ which is concave in $t$, equals $\tfrac12(a-b)^{2}\ge0$ at $t=0$, and equals $\tfrac12(\sqrt a-\sqrt b)^{2}(a+b+4\sqrt{ab})\ge0$ at $t=\sqrt{ab}$, hence is nonnegative on all of $[0,\sqrt{ab}]$.
\end{proof}

\begin{proof}[Proof of Theorem \ref{thm:perscale}]
Eq. \eqref{eq:eta}, \eqref{eq:fit} coupled with a triangle inequality and Lemma~\ref{lem:noise} imply $\tfrac1{\sqrt m}\big\||\Ac\hat{\vct{x}}_{c}|-|\Ac\solcs|\big\|_{2}\ \le\ \tfrac2{\sqrt m}\|\xi\|_{2}\leq 2\sqrt2\,\rho\,\norm{\vct{x}^{\star}}$, that concludes the proof with Lemma~\ref{lem:rip}.
\end{proof}

\section{Compliance with ethical standards}
\label{sec:ethics}

This is a theoretical and numerical-simulation study for which no ethical
approval was required.

 \section{Acknowledgments}
\label{sec:acknowledgments}

This work was supported by the Swiss National Science Foundation (SNSF) under Grant 200020\_219356 and Grant PZ00P2\_216211 and by the European Research Council (ERC)
through European Union’s Horizon 2020 (H2020), under Grant Agreement 101020573 FunLearn. 

The authors used Claude Opus 5.5 and Claude Fable 5.1 (Anthropic) to draft the manuscript text, to draft the Python code used in the experiments, and to check the proofs. All AI-generated content was verified and revised by the authors, who take full responsibility for the content of this paper.

\bibliographystyle{IEEEbib}
\bibliography{strings,refs}

\end{document}